\documentclass[journal]{IEEEtran}
\usepackage{cite}
\usepackage{amsmath,amssymb,amsfonts}
\usepackage{graphicx}
\usepackage{textcomp}
\usepackage{bm}
\usepackage{relsize}
\usepackage{amsmath}
\usepackage{amsmath, amsthm, amssymb}
\usepackage{float}
\usepackage{graphicx}
\usepackage{epstopdf}
\usepackage{lipsum}
\usepackage{caption}
\usepackage{algorithm}
\usepackage{algpseudocode}
\usepackage{verbatim}
\usepackage{calligra}
\usepackage[font={footnotesize}]{caption}
\usepackage{subfig}
\usepackage{xcolor}
\usepackage{mathtools}
\usepackage{stackengine}
\usepackage[scr=boondoxo,
scrscaled=1.15,]{mathalfa}
\usepackage{bbm}

\DeclareMathAlphabet{\mathpzc}{OT1}{pzc}{m}{it}
\DeclareMathAlphabet{\mathcalligra}{T1}{calligra}{m}{n}

\definecolor{bg}{RGB}{237,239,223}
\definecolor{frame}{RGB}{104, 85, 95}
\usepackage{adforn}
\usepackage{acronym} \input{Acronym}
\usepackage{siunitx}
\usepackage{booktabs}
\usepackage{xcolor}
\usepackage{array}
\usepackage{pgffor}
\usepackage{eurosym}
\usepackage{tikz}
\usepackage[table]{xcolor}
\newcommand{\dotscale}[3]{%
  \foreach \i in {1,...,#2}{%
    \ifnum\i>#1
      \textcolor{gray!45}{$\circ$}%
    \else
      \textcolor{#3}{$\bullet$}%
    \fi
  }%
}

\usepackage{eurosym}
\usepackage{verbatim}
\begin{document}
\title{Jack of All Trades, Master of What? \\ When and Where RISs Prevail or Fail}

 \author{
Aymen Khaleel,~\IEEEmembership{Member,~IEEE}, Abdulkadir Celik,~\IEEEmembership{Senior Member,~IEEE}, 
Aydin Sezgin,~\IEEEmembership{Senior Member,~IEEE}, and
Ahmed Eltawil,~\IEEEmembership{Senior Member,~IEEE}
\thanks{
}
}
\maketitle
\begin{abstract}
Reconfigurable intelligent surfaces (RISs) are among the most promising enabling technologies envisioned for sixth-generation (6G) wireless communications, owing to their unique ability to manipulate radio-frequency signals over the air. In recent years, a large body of research has explored their integration with legacy network infrastructure to enhance performance across various operational and structural aspects. However, two critical questions remain insufficiently addressed, leaving deployment decisions to rest on gains demonstrated under idealized assumptions. 1) under which use cases and operating conditions do RISs deliver their anticipated gain, and 2) when they fall short of it, or even degrade network performance.
Drawing on the distinctive features of RISs, this work identifies representative use cases in which they provide substantial performance enhancement over the most relevant legacy solutions under realistic system settings such as signaling overhead, mobility, and interference. Furthermore, considering their fundamental limitations, it examines representative scenarios in which their benefits may not justify their overall operational cost, or in which they detract from, rather than improve, network performance. Hence, this work delineates the boundary between the theoretical promise of RISs and their practical, cost-effective deployment, providing engineering insights for network operators and system designers.
\end{abstract}
\IEEEpeerreviewmaketitle

\section*{Introduction}
\IEEEPARstart{T}{he} sixth generation (6G) of wireless communications is envisioned to be built on a variety of pioneering enabling technologies, such as massive \ac{MIMO}, artificial intelligence-based network coordination, digital twins, and integrated sensing and communications. Among these, \acp{RIS} are expected to shape the propagation environment owing to their unique capability to engineer \ac{EM} waves. They consist of a planar array of subwavelength reflecting elements, typically made of metamaterials, which reflect signals passively without the need for power amplification. By electronically configuring these elements, \acp{RIS} can intelligently manipulate the reflected signal over the air \cite{RIS-types}. Considering these features, substantial research efforts have been devoted over the past few years to combining this emerging technology with legacy ones as a cost-effective \cite{cost}, energy-efficient \cite{NCR}, and easy-to-deploy solution. The reported gains cover a broad range of use cases, operating scenarios, and propagation environments, from coverage extension \cite{RIS-coverage} and spectral efficiency enhancement \cite{relay} to transceiver design \cite{simple}, sensing \cite{SIM-survey}, and physical-layer security \cite{RIShield}.

However, these unique \ac{RIS} features come with some essential limitations. Specifically, while they bring a new level of energy efficiency, the passiveness of the elements makes the \ac{RIS} unable to sense the propagation environment. Therefore, the \ac{CSI} required to configure the reflecting elements must be acquired at the \ac{BS}/\ac{UE}, and the resulting configuration sent back to the \ac{RIS} controller over a feedback link \cite{ch_est}. Another fundamental limitation is the double-fading path loss associated with the signal reflection, which substantially attenuates the reflected signal power. Furthermore, the poor spectral and spatial selectivity of the reflecting elements prevents the \ac{RIS} from filtering the signals it reflects, causing unintentional \ac{EMI} and contributing to the mutual interference between active nodes \cite{emi-exp-green}.

A considerable number of studies discussing the pros and cons of utilizing \acp{RIS} adopt optimistic assumptions that overlook real-world conditions. In this context, it is common in the literature to assume the availability of full \ac{CSI} and to evaluate the \ac{RIS} only for the \ac{UE} of interest, without considering its effect on other \acp{UE} that are spatially close to it or operating on adjacent channels. As a result, the reported applicability of \acp{RIS} spans almost every wireless use case and propagation environment, without distinguishing marginal from substantial gains or considering where a \ac{RIS} may fall short or even degrade performance. In contrast, this study adopts a more realistic approach to assessing \ac{RIS} performance, taking the distinctive features and the fundamental limitations of \acp{RIS} as the criteria for identifying where their advantage is genuine and where it is not. Accordingly, we examine representative scenarios in which the benefit of a \ac{RIS} is most apparent and those in which it is most severely compromised, accounting for realistic aspects such as channel estimation and configuration overhead, mobility, and interference. Hence, this study identifies the boundary between the conditions under which \acp{RIS} deliver substantial gain and those under which they fall short or degrade network performance, providing engineering insights for network operators and system designers.
\vspace{3mm}
 \section*{Distinctive Characteristics and Enabling Features}\label{sec:pros}
Despite the architectural differences between \ac{RIS} types, they share the same main building components and working mechanism \cite{RIS-types}. In this section, we list the main characteristics that distinguish \acp{RIS} from other wireless technologies and make them highly promising for next-generation wireless systems. Throughout this work, unless otherwise stated, the term \ac{RIS} refers to the reflective type, with other architectures also considered where relevant.
\subsection*{Low Implementation Cost}
\noindent A typical \ac{RIS} mainly consists of reflecting elements such as patch antennas, phase-shift units such as PIN diodes, and control lines connecting the elements to a main control unit such as a \ac{MCU}. Some prototypes report a per-unit-cell implementation cost of \euro{}1.35 using off-the-shelf components, which can be substantially reduced through mass production \cite{cost}. As will be discussed later, in some operating scenarios the phase shifts can be preconfigured at the manufacturing stage, and thus the \ac{RIS} can be used in a plug-and-play manner, eliminating the cost of the tunable phase-shift components and control circuitry (\ac{MCU}). Therefore, a \ac{RIS} offers very low, and in some scenarios negligible, implementation cost compared to other coverage-extension nodes in a typical wireless network, such as small or micro cells, \acp{NCR}, and \ac{AF}/\ac{DF} relays.

\subsection*{Low Power Consumption}
\noindent The total power consumption associated with \ac{RIS} operation can be given as \cite{power}
{\small \begin{align}P_{\text{RIS}}=&\underbrace{P_{\text{control board}}+P_{\text{total drive circuits}}}_{\text{static}}+P_{\text{UC}}\approx4.8+N\times \SI{0.43}{W},
\label{eq:power}
\end{align}}
\hspace{-0.15cm} where $N$ denotes the number of \ac{RIS} elements, and $P_{\text{control board}}$, $P_{\text{total drive circuits}}$, and $P_{\text{UC}}$ denote the power consumption associated with the control board circuit, the drive circuits, and the \ac{RIS} \ac{UC}, respectively. The empirical formula \eqref{eq:power} corresponds to the power consumption model of the majority of current \ac{RIS} implementation prototypes, which use 1-bit phase control (in PIN diode-based designs) and single polarization. Designs with $k$-bit control, $k>1$, incur a higher $P_{\text{total drive circuits}}$. Here, $P_{\text{control board}}$, associated with the \ac{FPGA} control board, is constant and constitutes the entire consumption in the \ac{RF} switch-based \ac{RIS}, whereas in the PIN and varactor diode-based \acp{RIS} its relative contribution diminishes as $N$ increases. Furthermore, energy-efficient \acp{FPGA} can consume as little as \SI{1.5}{W}, while using standard \acp{MCU} can reduce this to \SI{10}{mW}. In contrast, the main sources of power consumption in \acp{NCR} and \ac{DF} relays are the transmit power amplifier energy, the active \ac{RF} chain power consumption that includes the analog front-end transmit and receive circuitry, and the \ac{DBP} energy.
\subsection*{Deployment Degrees of Freedom}
\noindent Considering its main function of reflecting incoming signals and steering them, a \ac{RIS} offers many \ac{DoF} in terms of deployment location. In principle, a \ac{RIS} can be deployed at any location with a \ac{LoS} view of the \ac{Tx} and \ac{Rx}, enabling it to reshape the propagation environment in between. This is due to its simple installation and integration into the wireless network. Specifically, the operation of an \ac{NCR} requires cable connections for the power supply and the backhaul/control links. In contrast, due to their low power consumption, \acp{RIS} can be operated in different modes using wireless power harvesting or batteries, depending on the use case \cite{RIS-types}. Their simple and flexible form factor therefore makes them mountable on building facades, ceilings, windows, and billboards, in locations where installing an \ac{NCR} would be impractical. Moreover, due to their working principle, \acp{RIS} can be deployed in a plug-and-play manner by configuring the per-element phase shifts at the manufacturing stage, eliminating the need for a power supply and a feedback control link.
\subsection*{Over-the-Air Full-Duplex Signal Processing}
\noindent A unique capability of a \ac{RIS} is to manipulate the \ac{EM} wave as it propagates over its surface in both directions, enabling real-time interaction with the propagation environment in a \ac{FD} manner, that is, instantaneous relaying. Specifically, the signal can be steered without requiring active \ac{RF} chains, providing a more power-efficient beamforming method known as passive beamforming. Furthermore, the impinging signal can be modulated at the \ac{RIS} side by varying the reflection phase of the elements, embedding information different from that transmitted by the \ac{Tx}. This provides a new set of \ac{DoF} for processing the information signal in a power-efficient manner, without the processing noise and delay that active nodes such as \acp{NCR} and \ac{AF}/\ac{DF} relays incur through reception and retransmission.
\section*{\ac{RIS} Fundamental Limitations}\label{sec:cons}
\acp{RIS}, while offering the unique features discussed above, also have inherent limitations that need to be considered in the design of \ac{RIS}-assisted wireless systems. Accordingly, this section presents the main limitations associated with the \ac{RIS} hardware design and operating mechanism.
\subsection*{Double-Fading}
\noindent One of the fundamental and inherent limitations of \acp{RIS} is the double-fading, or multiplicative fading, effect. Specifically, in the far field of the \ac{RIS}, the power of the signal reflected decays with the product of the squared \ac{Tx}-\ac{RIS} and \ac{RIS}-\ac{Rx} distances. In contrast, an active node such as an \ac{NCR} retransmits with its own power amplifier, decouples the two hops and prevents the first-hop loss from cascading into the received power.
\subsection*{Lack of Sensing}
\noindent While the passiveness of the \ac{RIS} underlies its distinctive advantage of low power consumption, it also entails a fundamental limitation, namely the lack of sensing capability. Specifically, channel estimation cannot be performed at the \ac{RIS} due to the absence of sensing and active baseband signal processing. Without accurate  \ac{CSI}, the \ac{RIS} cannot realize its full passive beamforming gain, since codebook-based beam training recovers only part of it at the cost of additional training overhead.
\subsection*{Lack of Spectral and Spatial Selectivity}
\noindent \acp{RIS} are typically manufactured with a wide operating bandwidth, yet a single phase profile is applied across all of it at once. That profile can be optimized for one portion of the spectrum, such as a given set of subcarriers, while degrading the rest. Spatially, the same profile ties the accepted incident direction to the reflected one, so the surface cannot independently select what it receives and where it sends it, and signals arriving off-design are redirected uncontrollably rather than suppressed. A \ac{RIS} therefore has poor spectral and spatial selectivity \cite{BOI} \cite{emi-exp-green}, whereas an \ac{NCR} filters actively within its band, has decoupled receive and transmit beams, and can be scheduled in time or switched off.
\subsection*{From Limitations to a Common Bottleneck}
\begin{figure}[t]
 \centering  {\includegraphics[width=\columnwidth]{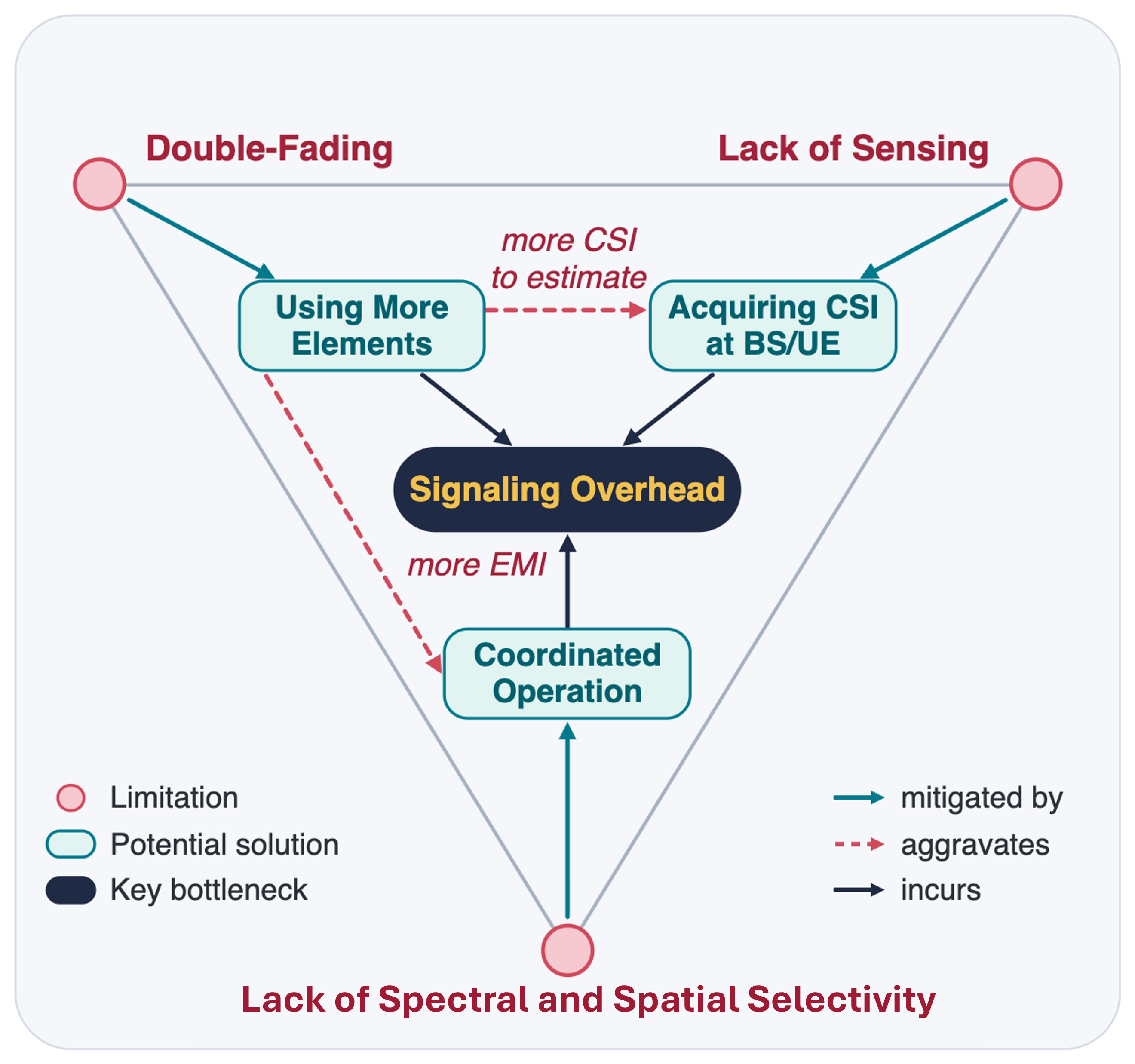}}
\caption{The interplay between the inherent limitations of RISs and their potential solutions.}
\label{fig:ris-issue}
 \end{figure}

\noindent Fig.~\ref{fig:ris-issue} summarizes the three fundamental \ac{RIS} limitations and their potential solutions, which collectively converge on signaling overhead as the key bottleneck. Specifically, to compensate for the double-fading propagation, the number of \ac{RIS} elements must be scaled up to raise the passive beamforming gain and boost the received signal power. To address the lack of sensing, the \ac{CSI} associated with the cascaded \ac{BS}-\ac{RIS}-\ac{UE} link needs to be acquired at the \ac{BS}/\ac{UE} side, and the resulting phase-shift configuration must then be sent to the \ac{RIS} through a dedicated feedback link. Finally, a potential solution for the \ac{EMI} resulting from the poor spectral and spatial selectivity is the coordinated operation of deployed \acp{RIS}, preventing them from indiscriminately reflecting the signals of coexisting active network nodes, such as multiple \acp{UE} and \acp{BS}. The signaling overhead manifests at two levels: at the link level, as the \ac{CEFO} required to optimize the \ac{RIS} configuration; and at the network level, as the coordination of a large number of deployed \acp{RIS} together with the other active network nodes.

Based on the features and limitations discussed in the previous two sections, we next investigate representative use cases in which \acp{RIS} prevail or fail.
\vspace{5mm}
\section*{When and Where \acp{RIS} Prevail} \label{sec:prevail}
Building on the distinctive features discussed previously, in this section we examine representative use cases and operating scenarios in which \acp{RIS} can provide substantial performance enhancement over the most relevant legacy solutions under realistic settings and system assumptions.
\subsection*{Energy-Efficient and Low-Cost Dynamic Coverage Reshaping}
\begin{figure*}[t]
    \includegraphics[width=\textwidth]{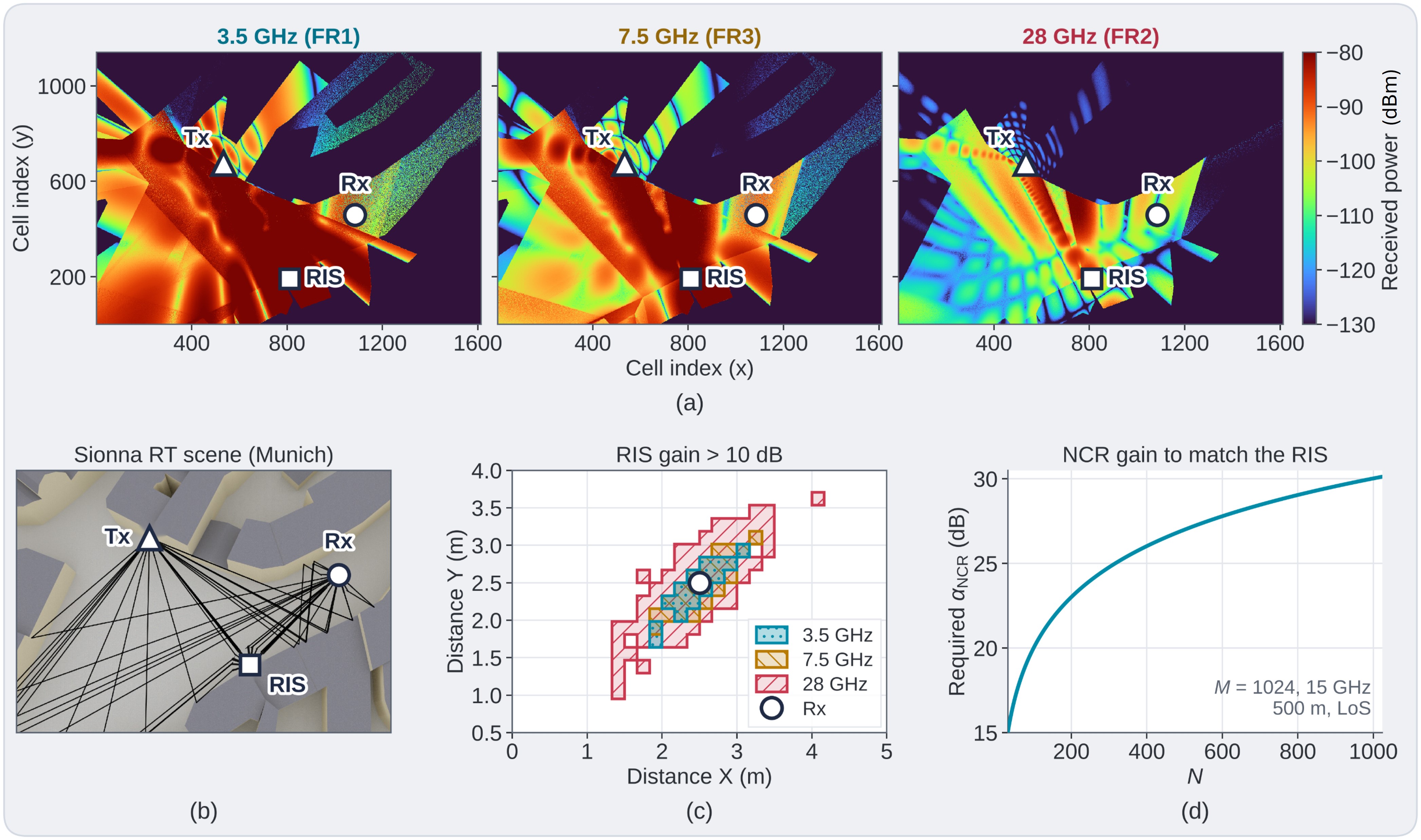}
  \caption{The impact of a \ac{RIS} in enhancing coverage over different frequency bands in an urban propagation environment: (a) the heat maps of the wireless coverage for FR1 ($3.5~\unit{GHz}$), FR3 ($7.5~\unit{GHz}$), and FR2 ($28~\unit{GHz}$); (b) the scene preview for Munich city using Sionna ray tracing; (c) the coverage enhancement provided by the \ac{RIS} deployment, where the hatched area corresponds to the \ac{Rx} points at which the channel gain improves by more than $10~\unit{dB}$ compared with the case without a \ac{RIS}; and (d) the amplification gain $\alpha_\text{NCR}$ required by an \ac{NCR} to match the \ac{SNR} of a \ac{RIS} of increasing size, with $\beta=-60~$dB. In (a)--(c), the \ac{Tx} employs a \ac{UPA} of $8\times8$, $16\times8$, and $32\times16$ elements at $3.5$, $7.5$, and $28~\unit{GHz}$, respectively, the \ac{RIS} aperture is fixed at \SI{1}{\meter} $\times$ \SI{1}{\meter}, and the \ac{Tx}, \ac{RIS}, and \ac{Rx} heights are \SI{15}{\meter}, \SI{7.5}{\meter}, and \SI{1.7}{\meter}, respectively.
  }
    \label{fig:coverage}
\end{figure*}

\noindent Figs.~\ref{fig:coverage}(a)-(c) shows the wireless coverage for a \ac{RIS}-assisted wireless network, where the \ac{RIS} is deployed to extend coverage to a dead-spot region and compensate for a direct link blocked by buildings in the urban propagation environment shown in Fig.~\ref{fig:coverage}(b). The coverage becomes weaker and sparser as we move to higher frequency bands, as shown in Fig.~\ref{fig:coverage}(a). In Fig.~\ref{fig:coverage}(c), the coverage enhancement provided by the \ac{RIS} becomes more apparent as the operating frequency increases. This is because, at higher frequencies such as the millimeter-wave \ac{FR2}, the channel becomes sparser, with fewer effective multipath components for the signal to propagate around obstacles. Here, the benefit of the \ac{RIS} becomes essential, as it provides an alternative reflection link that extends coverage and reduces the outage probability. In contrast, at lower frequencies such as the sub-6~GHz \ac{FR1}, the rich-scattering propagation provides relatively strong multipath components for the signal to reach behind obstacles, reducing the benefit associated with the \ac{RIS} deployment. The upper mid-band \ac{FR3} therefore lies in between, where the \ac{RIS} deployment can provide a moderate level of coverage enhancement. In such blockage-dominated conditions, the conventional alternatives are \ac{DF} relays, \acp{NCR}, and small or micro cells. Against these, \acp{RIS} emerge as a strong competitor in terms of coverage flexibility, implementation cost, and energy efficiency, as discussed next.
\subsubsection*{Coverage Flexibility and Control}
\noindent \acp{RIS} of different types can be utilized to flexibly extend and reshape coverage across various operating scenarios and propagation environments \cite{RIS-coverage}. For outdoor-to-outdoor coverage, a  reflective RIS placed in a strategic location provides a virtual \ac{LoS} link to dead zones caused by blockage of the \ac{BS}-\ac{UE} direct link. Outdoor-to-indoor coverage is more challenging, since walls and even window glass severely attenuate signals at \ac{FR2}; here, a transmissive RIS or a \ac{STAR-RIS} can capture outdoor signals and passively beamform them indoors. In this context, the \ac{STAR-RIS} can serve both sides simultaneously at the cost of splitting the incident power. Indoors, in offices, shopping malls, airports, or stadiums, \acp{NCR} offer only coarse control, since their relatively small arrays produce wide beams selected from a predefined codebook. In contrast, the large aperture and per-element tunability of a \ac{RIS} allow narrower beams and arbitrary phase profiles, reshaping the effective channel geometry to create customized coverage maps.
\subsubsection*{Energy Efficiency}
\noindent Leveraging its large number of tunable reflecting elements, a \ac{RIS} can achieve a high passive beamforming gain that substitutes for the amplification an \ac{NCR} would require to deliver the same \ac{SNR} at the receiver \cite{NCR},
\begin{align}
\alpha_{\text{NCR}} = \frac{N}{\sqrt{1 - N^2 M \beta}},
\end{align}
where $\alpha_{\text{NCR}}$, $\beta$, and $M$ correspond to the amplification gain required by the \ac{NCR}, the \ac{BS}--\ac{RIS}/\ac{NCR} channel gain, and the number of antennas at the \ac{BS} side, respectively. As Fig.~\ref{fig:coverage}(d) shows, the required amplification gain grows from about \SI{15}{dB} to \SI{30}{dB} as the \ac{RIS} size increases, so a larger \ac{RIS} displaces an increasingly power-hungry active node, indicating the \ac{RIS} as an energy-efficient solution for coverage extension.
\subsubsection*{Low Cost}
\noindent Considering the \ac{CAPEX}, compared with \ac{BS}-based cells, \ac{RIS} electronics are considerably cheaper, especially under mass production. Moreover, owing to their light weight, the costs of towers and their installation can be saved by fitting \acp{RIS} within billboards or on walls, while connection costs are also reduced by the simple control channel required. Regarding the \ac{OPEX}, the passiveness of \acp{RIS} and their low-power configuration mechanism effectively reduce the electricity bill, a major factor in operating costs. In addition, installing them within billboards makes the rental cost of \acp{RIS} much lower than that of \ac{BS} towers. In this context, studies report a total cost of ownership up to $78\%$ lower than that of \ac{BS}-based micro cells \cite{cost}.
\subsection*{Spectral Efficiency  Enhancement in \ac{LoS}-Dominated Channels}
\begin{figure}[t!]
\includegraphics[width=\columnwidth]{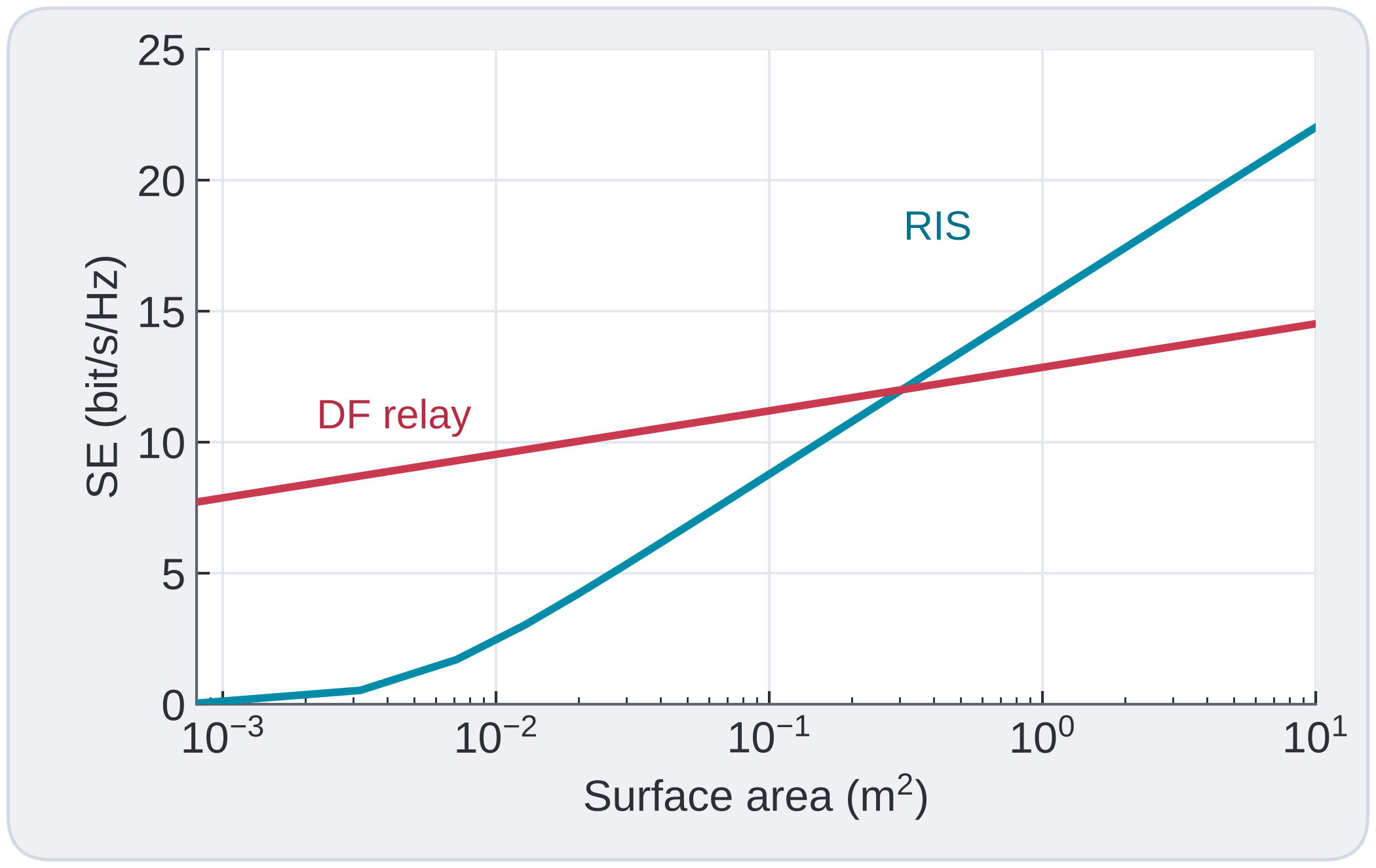}
    \caption{Spectral efficiency enhancement in a \ac{LoS}-dominated channel with no direct link, comparing a \ac{RIS} with a \ac{DF} relay, where for the relay the surface area is the sum of the effective areas of the isotropic antennas used, with simulation parameters detailed in \cite{relay}.}
    \label{fig:SE_LoS}
\end{figure}

\noindent Sparse, highly directional channels dominated by a \ac{LoS} path provide favorable propagation conditions for \acp{RIS}, for two reasons. First, unlike multipath, a \ac{LoS} signal offers strong illumination of the \ac{RIS} surface, alleviating the double-fading associated with the signal reflection. Second, and most importantly, \ac{BS}-\ac{RIS}-\ac{UE} \ac{LoS} propagation offers a geometrically structured channel that can be readily estimated using only two parameters: the \ac{AoA} and the \ac{AoD} \cite{ch_est}. Considering the fixed locations of the \ac{BS} and the \ac{RIS}, an accurate \ac{AoA} can be obtained and used to fully compute the \ac{BS}-\ac{RIS} \ac{CSI}, while minimal pilot overhead is required to estimate the \ac{AoD} of the \ac{RIS}-\ac{UE} link. Accurate \ac{CSI} enables the \ac{RIS} to provide a high passive beamforming gain that effectively boosts the \ac{SNR}, and thus enhances the \ac{SE}. Fig.~\ref{fig:SE_LoS} compares a \ac{RIS} and a \ac{DF} relay in terms of \ac{SE} enhancement. The \ac{RIS} surpasses the \ac{DF} relay once the surface area exceeds roughly \SI{0.4}{m^2}, with the margin widening as the area grows, benefiting from \ac{FD} operation and from a large reflecting area with minimal power consumption, in contrast to half-duplex relaying \cite{relay}.
\subsection*{Simplified \ac{RF} Transceiver Design}
\noindent The cost and power consumption of active \ac{RF} chains, one per antenna in fully digital architectures, represent a bottleneck for the large-scale realization of \ac{FR2} and \ac{THz} transceivers. In this context, \acp{RIS} can be utilized beyond being supportive modules for existing wireless systems; rather, they can be used to redesign these systems to reduce complexity and cost, or to enhance performance. Specifically, leveraging independent tuning of phase and amplitude at individual \ac{RIS} elements, over-the-air signal processing can be collectively achieved, where the aggregate contribution of tunable elements provides distributed control over signal propagation and channel conditions. Accordingly, some baseband signal processing functions can be partially offloaded from the \ac{RF} chain to the \ac{RIS} side, reducing the cost, complexity, and power consumption of active \ac{RF} processing. Along these lines, a more advanced version of \acp{RIS}, known as \ac{SIM}, has recently been proposed, in which multiple layers of metasurfaces are stacked. \acp{SIM} perform over-the-air processing as the wave propagates through the different stacked layers, enabling new communication, sensing, and computation capabilities \cite{SIM-survey}. Specifically, the \ac{MIMO} precoding and combining processes are shifted from the \ac{DBP} to the wave domain, avoiding the need for high-resolution analog-to-digital converters and digital-to-analog converters, as well as a large number of \ac{RF} chains, and thus effectively reducing the power consumption. Following a different approach, the authors in \cite{simple} proposed and experimentally validated multiple simplified-architecture transmitters through a mapping between \ac{EM} properties and baseband information symbols, creating \ac{EM}-based direct modulation without the need for mixers and \acp{DAC}. These examples show clear potential for \acp{RIS} to accelerate the hardware realization of \ac{FR2} and \ac{THz} transceivers, beyond power-hungry solutions such as fully digital beamforming or hybrid alternatives that trade performance for a reduced number of \ac{RF} chains.
\subsection*{Engineering Favorable Channel Propagation}
\noindent Beyond \ac{SNR} maximization, \acp{RIS} can perform sophisticated over-the-air signal processing to engineer the propagation channel. Specifically, considering a \ac{MIMO} system operating with a strong \ac{LoS} link, the channel exhibits rank deficiency due to the high spatial correlation between different \ac{Tx}-\ac{Rx} antenna elements. Here, the \ac{RIS} can be deployed between the \ac{Tx} and \ac{Rx} and configured to de-correlate these channels \cite{ak-rank} by controlling the way these \ac{Tx}-\ac{Rx} antennas interact at the \ac{RIS} surface. This is achievable when both the \ac{Tx} and \ac{Rx} lie within the near-field region of the \ac{RIS}, where the formed beams are both angle- and distance-dependent, providing greater flexibility to restructure the signal propagation through the channel. Furthermore, in the context of wireless privacy, a \ac{RIS} can be configured to disturb the propagation environment, thereby destroying the information that the channel implicitly carries about the \ac{Tx} and/or the physical objects located between the \ac{Tx} and \ac{Rx} \cite{RIShield}. The RIS thus manipulates the channel over the air, adding new \ac{DoF} to the system design, where, in some cases, no hardware or software modification is required at the \ac{Tx}/\ac{Rx} side \cite{ak-rank,RIShield}. These capabilities go beyond what an \ac{NCR} can offer, since it can only mitigate channel impairments by amplifying the signal and cannot change how the channel behaves.
\vspace{5mm}
 \section*{When and Where \acp{RIS} Fail}\label{sec:fail}
Considering the fundamental limitations discussed previously, in this section we identify representative scenarios in which the benefits of \acp{RIS} may not justify their overall operational cost, or in which \acp{RIS} themselves become a source of performance degradation.
\subsection*{Overhead-Limited Regimes}
\noindent As discussed previously, the lack of sensing capability means that the \ac{CSI} must be acquired at the \ac{BS}/\ac{UE} side, and the optimized phase configuration fed back to the \ac{RIS}, creating a considerable signaling overhead. Crucially, the \ac{RIS} delivers its gain only while the cost of acquiring and applying this configuration remains small relative to the interval over which that configuration stays valid. In what follows, we discuss two scenarios that break this balance from opposite directions.
\subsubsection*{Rich-Scattering Environments}
\noindent When operating at \ac{FR1}, the longer wavelength allows signals to penetrate and diffract around objects more effectively than at \ac{FR2}, so the propagation environment tends to be rich in scattering, with non-negligible multipath components that compensate for the obscured \ac{LoS} link. Therefore, deploying \acp{RIS} in such environments effectively limits their potential gain in two respects. First, the relatively strong multipath propagation improves coverage, diminishing the marginal benefit offered by the \ac{RIS} as a blockage-avoidance solution, as shown in Figs.~\ref{fig:coverage}(a)-(c). Second, in such propagation conditions, estimating the \ac{BS}-\ac{RIS}-\ac{UE} channel is expected to be prohibitively challenging, due to the lack of sensing capability of the \ac{RIS} and its practical implementation with a large number of elements \cite{ch_est}. Consequently, without accurate \ac{CSI}, the phase-shift matrix cannot be optimized and the \ac{RIS} loses its most essential capability, namely passive beamforming.

The interplay between the channel estimation problem and the achievable passive beamforming gain of the \ac{RIS} is captured in the following \ac{SE} expression
\begin{align}
\text{SE}=\big(1-\frac{T_E + T_F}{T_\text{CT}}\big)\log_2\left(1+\text{SNR}(N)\right), \text{b/s/Hz},\label{eq:SE}
\end{align}
where $T_E$, $T_F$, $T_\text{CT}$, and $\text{SNR}(N)$ denote the time associated with the channel estimation, the time associated with the \ac{BS}-\ac{RIS} feedback link, the channel coherence time, and the signal-to-noise ratio associated with the \ac{RIS} passive beamforming, respectively. Here, $T_\text{CEFO}=T_E+T_F$, where $T_\text{CEFO}\propto N$ and $T_\text{CEFO}\leq T_\text{CT}$, scaling with the number of parameters to be estimated, and $\text{SNR}\propto N^2$ due to the coherent combining of the reflected signals. The resulting \ac{SE} enhancement is therefore uncertain, being penalized by the overhead on one side and boosted by the passive beamforming gain of the \ac{RIS} on the other.

\begin{figure}[t]
\includegraphics[width=\columnwidth]{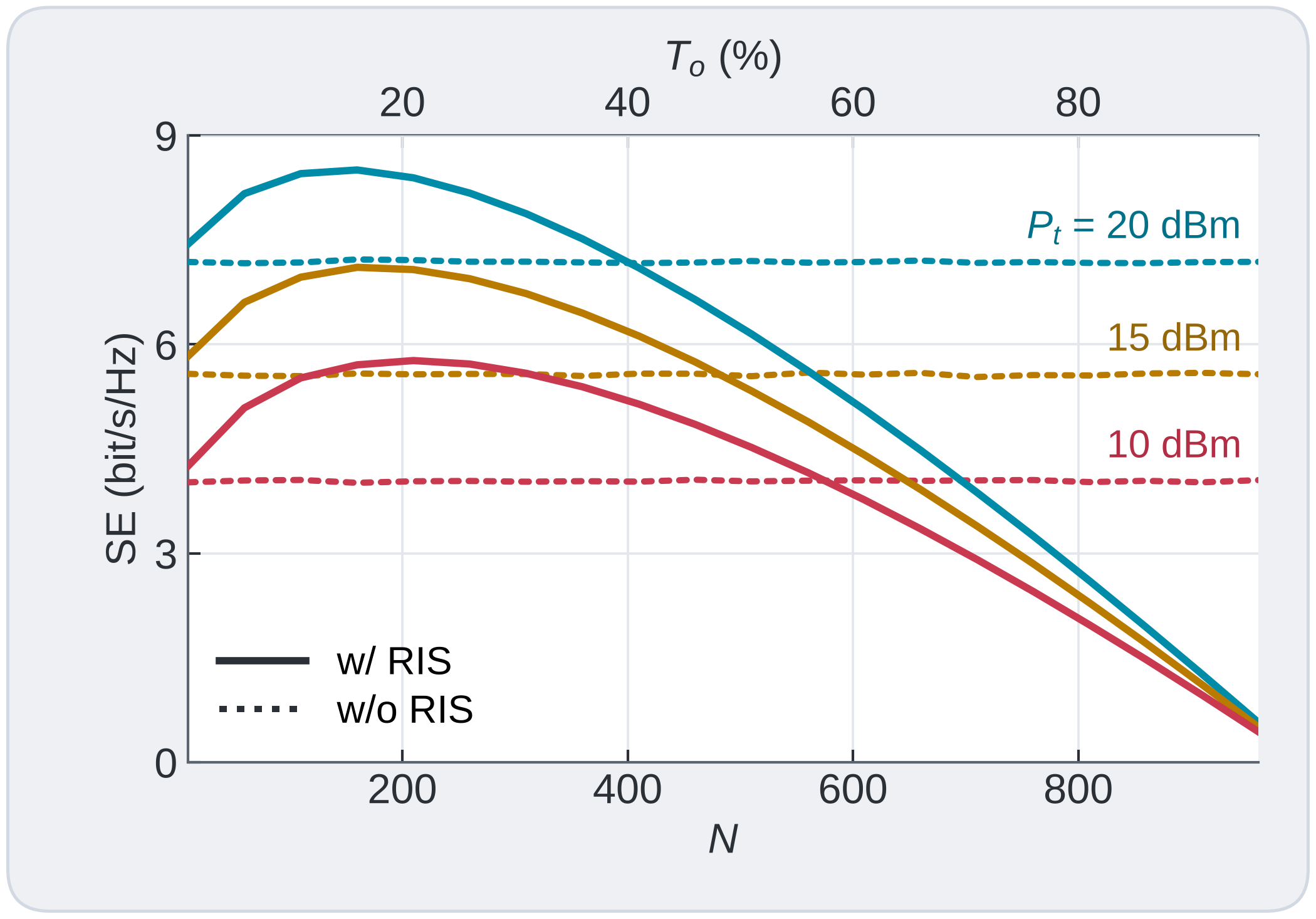}
    \caption{The trade-off between the passive beamforming gain and the \ac{CEFO} as the number of \ac{RIS} elements grows, reflected in the \ac{SE} performance. Here, different power levels of the direct link are considered, indicating when the \ac{RIS} enhances or degrades performance.}
    \label{fig:CEFO}
\end{figure}

In Fig.~\ref{fig:CEFO}, we consider such a rich-scattering environment, represented by a flat Rayleigh fading channel with a \ac{SISO} setup, to reveal the impact of the signaling overhead on the overall \ac{SE} performance. The figure shows the impact of the signaling overhead ratio $T_o=T_\text{CEFO}/T_\text{CT}$ and of $N$ for different power levels ($P_t$) of the direct link. Note that the direct link here corresponds to the non-\ac{LoS} multipath component of the transmitted signal observed by the receiver. While increasing $N$ corresponds to a higher passive beamforming gain, it also means a higher \ac{CEFO}, and thus the determining factor for the system \ac{SE} performance becomes the channel \ac{CT}. This behavior is emphasized with a relatively strong \ac{BS}-\ac{UE}  direct link, where the higher baseline narrows the margin over which the passive beamforming gain can compensate for the \ac{CEFO} burden, resulting in an overall degradation rather than an enhancement of the end-to-end performance. Therefore, if $N$ and $T_o$ are large while the direct link is already strong, the \ac{RIS} may not only fail to enhance the \ac{SE} but could even degrade performance in rich-scattering environments characterized by numerous scatterers and the absence of a strong \ac{RIS}-\ac{BS}/\ac{UE} \ac{LoS} component. This effect is expected to become more pronounced under frequency-selective fading, multi-antenna \ac{BS}/\acp{UE}, and multi-user scenarios, since the \ac{CEFO} scales with each of these dimensions.

\subsubsection*{Mobility-Sensitive Channels}
\noindent Under mobility, the higher carrier frequencies of \ac{FR2} induce significant Doppler shifts even at moderate relative velocities, shortening $T_\text{CT}$ and causing channel aging, whereby the acquired \ac{CSI} becomes outdated before it is applied \cite{RIS-aging-mobility}. Furthermore, tracking the narrow beams at such frequencies adds another layer of signaling overhead and reduces the effective transmission time, since the phase-shift configuration must be re-aligned in real time as the \ac{UE} moves. The delay associated with the channel estimation and feedback stages therefore results in a beam-misalignment problem that degrades the link reliability. In terms of the \ac{SE} expression in \eqref{eq:SE}, this regime is the counterpart of the previous one. Specifically, rather than inflating $T_\text{CEFO}$, mobility reduces $T_\text{CT}$, so that under conventional estimation-and-feedback schemes the \ac{RIS} fails to deliver its expected gain once $T_\text{CT}$ falls below the combined estimation and feedback time. Accordingly, performance guarantees are hard to realize when integrating \acp{RIS} into systems operating under \ac{URLLC} conditions, where the resulting misalignment translates into outage within a hard latency budget.

\subsection*{Interference-Limited Networks}
\noindent Beyond the overhead-driven failures discussed above, a \ac{RIS} can also degrade performance through the signals it reflects. Deploying \acp{RIS} in dense networks can disturb the propagation environment and cause or amplify unintended \ac{EMI} due to their poor spectral and spatial selectivity \cite{BOI} \cite{emi-exp-green}. In what follows, we discuss scenarios in which \acp{RIS} can become a source of performance degradation in the network, both for the \acp{UE} they serve and for other links.

\subsubsection*{Counterproductive Reflection}
\begin{figure}[t]
\includegraphics[width=\columnwidth]{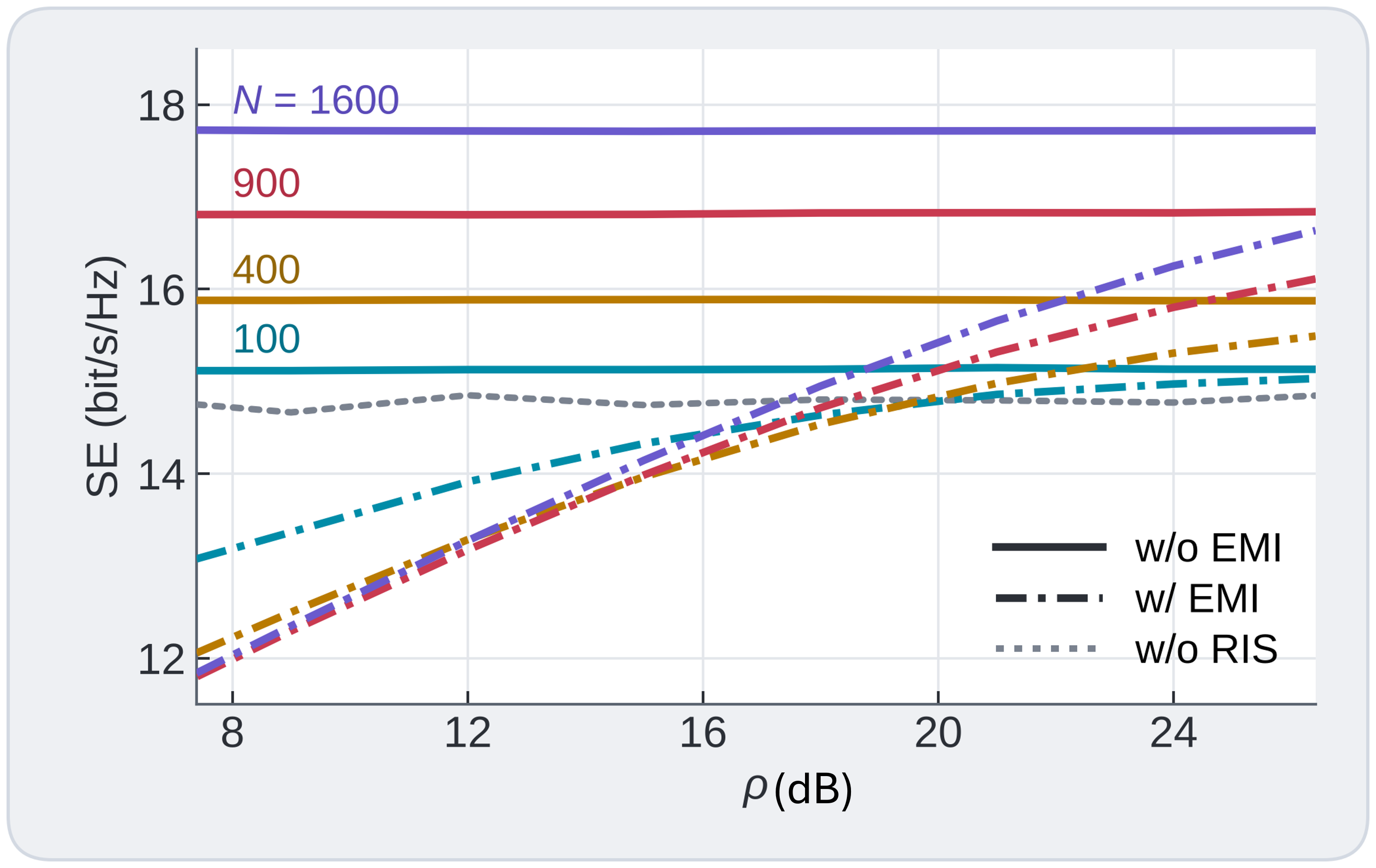}
    \caption{The impact of \ac{EMI} on a \ac{RIS}-assisted wireless communication system \cite{EMI}, with a $23~\unit{dBm}$ transmit power.
    }
    \label{fig:EMI}
\end{figure}

\noindent Consider a \ac{RIS}-assisted \ac{SISO} system in a densely built environment, such as an urban street canyon or a crowded venue, where both the \ac{BS}-\ac{RIS}-\ac{UE} channel and the \ac{EMI} arising from the surrounding active nodes experience isotropic scattering conditions \cite{EMI}. In this scenario, the typical role of the \ac{RIS} is to maximize the \ac{SNR} at the receiver through passive beamforming, thereby boosting the \ac{SE} of the link. However, owing to its poor spatial selectivity, the \ac{RIS} unintentionally reflects the \ac{EMI} along with the signal of interest. To focus on the \ac{EMI} effect, the \ac{CSI} required for passive beamforming is assumed to be available, which is a standalone challenge, as discussed above. Fig.~\ref{fig:EMI} illustrates the performance of such a \ac{RIS}-assisted link, showing the impact of the \ac{EMI} on the \ac{SE} experienced by the \ac{UE}, where $\rho$ denotes the signal-to-\ac{EMI} power ratio observed at the \ac{RIS} side. It can be seen that, although the passive beamforming gain nominally grows with $N$, the benefit of increasing $N$ is not guaranteed. Specifically, at low $\rho$, a larger $N$ degrades rather than enhances the end-to-end performance, as the reflected \ac{EMI} limits the achievable passive beamforming gain. In contrast, at high $\rho$ the performance improves, though less than in the absence of \ac{EMI}. Furthermore, between these two regimes lie crossover points at which the sign of the $N$ effect reverses. Consequently, the \ac{RIS}-assisted link can perform worse than the direct link without a \ac{RIS}, and increasing $N$, the conventional remedy for double-fading, ceases to be reliable once the \ac{EMI} level exceeds the crossover threshold. By comparison, an \ac{NCR} is better positioned to manage such situations, since it can be switched on and off across time slots in coordination with the \ac{BS}, although it too remains subject to co-channel interference within its operating band.
\subsubsection*{Collateral Interference}
\noindent Whereas the previous scenario concerns the \ac{UE} that the \ac{RIS} is intended to serve, the same indiscriminate reflection also harms other links. Specifically, while the phase shifts of the \ac{RIS} are optimized for a specific \ac{UE}, the \ac{RIS} simultaneously acts as a source of interference to other \acp{UE} that are spatially close to the served one or operating on adjacent channels. Furthermore, the more \acp{UE} that are both within the field of view of the \ac{RIS} and in close proximity to it, the more likely it is to cause mutual interference between them by indiscriminately reflecting their signals to each other. The problem becomes considerably more challenging when the deployed \acp{RIS} belong to different \acp{MNO}. Within a single operator, such interference can be managed through network-level coordination, at the cost of additional signaling overhead. However, between different operators, the required coordination may not be available at all, since competing \acp{MNO} do not have an established protocol to share scheduling and phase-configuration information in real time. \ac{NCR} transmission, on the other hand, is scheduled by the network, so within an operator the resulting interference footprint is coordinated within the control plane by construction, making the mutual interference much easier to handle.

These effects have recently been examined experimentally. The authors in \cite{emi-exp-green} reported measurements of the \ac{EMI} caused by a \ac{RIS} in co-channel and adjacent-channel scenarios. The results show a clear negative impact on links other than the one being served, in terms of both received power and error vector magnitude. The negative effect persists outside the nominal frequency range of the \ac{RIS} and is not mitigated by carrier frequency separation. This suggests that frequency planning alone may be insufficient to isolate neighboring links from the impact of the \ac{RIS}.
\vspace{3mm}
\section*{Conclusion}
In this study, we have adopted a more realistic approach to assessing the performance of \acp{RIS} across different operating scenarios and system setups. Specifically, we have discussed the scenarios in which \acp{RIS} provide substantial gain, spanning coverage reshaping, spectral efficiency enhancement, transceiver simplification, and channel engineering, as well as those in which they fail or become a source of performance degradation. In this context, a consistent boundary emerges: \acp{RIS} prevail in sparse, blockage-dominated, and quasi-static settings, whereas they fail where the channel is rich in scattering, rapidly varying, or shared with uncoordinated links. At the core of this boundary is the signaling overhead required to acquire and apply the \ac{RIS} configuration, which the conventional remedies for the other limitations only aggravate. Accordingly, careful consideration is needed when designing \ac{RIS}-assisted systems, jointly accounting for the intended use case, the propagation environment, and the performance metric to be enhanced. Otherwise, \acp{RIS} may provide only marginal gain that does not justify their hardware and operational cost, or even degrade performance by becoming a harmful component of the network.
\ifCLASSOPTIONcaptionsoff
  \newpage
\fi

\bibliographystyle{IEEEtran}
\bibliography{bibfile}

@article{BOI,
  author  = {Alexandropoulos, George C. and others},
  title   = {{RIS}-Enabled Smart Wireless Environments: Deployment Scenarios, Network Architecture, Bandwidth and Area of Influence},
  journal = {EURASIP J. Wireless Commun. Netw.},
  volume  = {2023},
  number  = {1},
  pages   = {103},
  month   = oct,
  year    = {2023},
}

@ARTICLE{RIS-aging-mobility,
  author={Y. Chen and Y. Wang and J. Zhang and P. Zhang and L. Hanzo},
  journal={IEEE Veh. Technol. Mag.},
  title={Reconfigurable intelligent surface ({RIS})-aided vehicular networks: {T}heir protocols, resource allocation, and performance},
  year={2022},
  volume={17},
  number={2},
  pages={26--36},
  month={Jun.},
  doi={10.1109/MVT.2022.3158046}}

@ARTICLE{SIM-survey,
  author={An, Jiancheng and Yuen, Chau and Renzo, Marco Di and Bennis, Mehdi and Debbah, Mérouane and Hanzo, Lajos},
  journal={IEEE Commun. Surveys Tuts.}, 
  title={Stacked Intelligent Metasurface-Aided Wave-Domain Signal Processing: From Communications to Sensing and Computing}, 
  year={Aug. 2026},
  volume={28},
  number={},
  pages={7021-7047},}

@ARTICLE{RIS-coverage,
  author={J. Sang and Y. Yuan and W. Tang and Y. Li and X. Li and S. Jin and Q. Cheng and T. J. Cui},
  journal={IEEE Wireless Commun.},
  title={Coverage enhancement by deploying {RIS} in {5G} commercial mobile networks: {F}ield trials},
  year={2024},
  volume={31},
  number={1},
  pages={172--180},
  month={Feb.},
  doi={10.1109/MWC.011.2200356}}

@misc{emi-exp-green,
  title={An experimental assessment of the spatial and frequency selectivity of reconfigurable intelligent surfaces},
  author={C. Morin and L. S. Cardoso and M. Guillaud and A. Shokair and Y. Nasser and A. Hennequart and G. Lerosey},
  year={2026},
  note={\textit{arXiv:2606.26808}}
}

@ARTICLE{SIM,
  author={J. An and C. Xu and D. W. K. Ng and G. C. Alexandropoulos and C. Huang and C. Yuen and L. Hanzo},
  journal={IEEE J. Sel. Areas Commun.},
  title={Stacked intelligent metasurfaces for efficient holographic {MIMO} communications in {6G}},
  year={2023},
  volume={41},
  number={8},
  pages={2380--2396},
  month={Aug.},
  doi={10.1109/JSAC.2023.3288261}}

@INPROCEEDINGS{ak-rank,
  author={A. Khaleel and A. Sezgin},
  booktitle={Proc. Joint Eur. Conf. Netw. Commun. \& 6G Summit (EuCNC/6G Summit)},
  title={{RIS}-assisted rank enhancement with commodity {WiFi} transceivers: {R}eal-world experiments},
  year={2026},
  pages={1010--1014},
  doi={10.1109/EuCNC/6GSummit68295.2026.11577313}}

@ARTICLE{power,
  author={J. Wang and W. Tang and J. C. Liang and L. Zhang and J. Y. Dai and X. Li and S. Jin and Q. Cheng and T. J. Cui},
  journal={IEEE Trans. Commun.},
  title={Reconfigurable intelligent surface: {P}ower consumption modeling and practical measurement validation},
  year={2024},
  volume={72},
  number={9},
  pages={5720--5734},
  month={Sep.}}

@inproceedings{RIShield,
  title={{IRShield}: {A} countermeasure against adversarial physical-layer wireless sensing},
  author={P. Staat and S. Mulzer and S. Roth and V. Moonsamy and M. Heinrichs and R. Kronberger and A. Sezgin and C. Paar},
  booktitle={Proc. IEEE Symp. Secur. Privacy},
  pages={1705--1721},
  year={2022},
  month={May}
}

@misc{NCR,
  title={{NCR} vs. passive/active {RIS}: {H}ow much {NCR} amplification is required to beat {RIS}?},
  author={{\"O}. T. Demir and O. A. Topal and C. Cavdar and E. Bj{\"o}rnson},
  year={2026},
  note={\textit{arXiv:2603.19999}}
}

@ARTICLE{RIS-types,
  author={E. Basar and G. C. Alexandropoulos and Y. Liu and Q. Wu and S. Jin and C. Yuen and O. A. Dobre and R. Schober},
  journal={IEEE Veh. Technol. Mag.},
  title={Reconfigurable intelligent surfaces for {6G}: {E}merging hardware architectures, applications, and open challenges},
  year={2024},
  volume={19},
  number={3},
  pages={27--47},
  month={Sep.},
  doi={10.1109/MVT.2024.3415570}}

@article{cost,
  title={Data-driven analysis of the cost-performance trade-off of reconfigurable intelligent surfaces in a production network},
  author={M. Rossanese and A. Garcia-Saavedra and A. E. Lutu and X. Costa-Perez},
  journal={Proc. ACM Netw.},
  volume={1},
  number={CoNEXT3},
  pages={1--20},
  year={2023},
  month={Dec.}
}

@ARTICLE{simple,
  author={Q. Cheng and L. Zhang and J. Y. Dai and W. Tang and J. C. Ke and S. Liu and J. C. Liang and S. Jin and T. J. Cui},
  journal={Proc. IEEE},
  title={Reconfigurable intelligent surfaces: {S}implified-architecture transmitters---from theory to implementations},
  year={2022},
  volume={110},
  number={9},
  pages={1266--1289},
  month={Sep.},
  doi={10.1109/JPROC.2022.3170498}}

@ARTICLE{relay,
  author={E. Bj{\"o}rnson and {\"O}. {\"O}zdogan and E. G. Larsson},
  journal={IEEE Commun. Mag.},
  title={Reconfigurable intelligent surfaces: {T}hree myths and two critical questions},
  year={2020},
  volume={58},
  number={12},
  pages={90--96},
  month={Dec.},
  doi={10.1109/MCOM.001.2000407}}

@ARTICLE{URLLC,
  author={Almekhlafi, Mohammed and Arfaoui, Mohamed Amine and Assi, Chadi and Ghrayeb, Ali},
  journal={IEEE Internet Things Mag.}, 
  title={Enabling {URLLC} Applications Through Reconfigurable Intelligent Surfaces: Challenges and Potential}, 
  year={2022},
  volume={5},
  number={1},
  pages={130-135},
  doi={10.1109/IOTM.007.2100124}}

@ARTICLE{EMI,
  author={A. {de Jesus Torres} and L. Sanguinetti and E. Bj{\"o}rnson},
  journal={IEEE Wireless Commun. Lett.},
  title={Electromagnetic interference in {RIS}-aided communications},
  year={2022},
  volume={11},
  number={4},
  pages={668--672},
  month={Apr.},
  doi={10.1109/LWC.2021.3124584}}

@ARTICLE{ch_est,
  author={A. L. Swindlehurst and G. Zhou and R. Liu and C. Pan and M. Li},
  journal={Proc. IEEE},
  title={Channel estimation with reconfigurable intelligent surfaces---a general framework},
  year={2022},
  volume={110},
  number={9},
  pages={1312--1338},
  month={Sep.},
  doi={10.1109/JPROC.2022.3170358}}
 \vspace{-10cm}
 {\IEEEbiographynophoto{Aymen Khaleel} received his Ph.D. in electrical and electronics engineering from Koç University, Istanbul, Turkey, in 2023. He is currently a postdoctoral researcher at Ruhr-University Bochum, Bochum, Germany.}
 \vspace{-10cm}
 {\IEEEbiographynophoto{Abdulkadir Celik} received a Ph.D. in double majors of
electrical engineering and computer engineering from Iowa
State University, Ames, IA, USA, in 2016. He is currently an
associate professor at the University of Southampton.}
 \vspace{-10cm}
 {\IEEEbiographynophoto{Aydin Sezgin} received his Ph.D. degree in electrical
engineering from the Technische Universität Berlin, Berlin, Germany, in 2005. He is currently a full Professor at  Ruhr-University Bochum, Bochum, Germany.}
 \vspace{-10cm}
  {\IEEEbiographynophoto{ Ahmed M. Eltawil} received his Ph.D. degree in electrical
engineering from the University of California, Los Angeles,
CA, USA, in 2003. He is currently a full professor at King Abdullah University of Science and Technology, Thuwal, Saudi Arabia.}
  {\endIEEEbiographynophoto}
\end{document}